\documentclass[%
 aip,
 cha,
 amsmath,amssymb,
 reprint,%
]{revtex4-1}

\usepackage{graphicx}%
\usepackage{bm}%

\usepackage[utf8]{inputenc}
\usepackage[T1]{fontenc}
\usepackage{mathptmx}
\usepackage{etoolbox}
\usepackage{xcolor}

\makeatletter
\def\@email#1#2{%
 \endgroup
 \patchcmd{\titleblock@produce}
  {\frontmatter@RRAPformat}
  {\frontmatter@RRAPformat{\produce@RRAP{*#1\href{mailto:#2}{#2}}}\frontmatter@RRAPformat}
  {}{}
}%
\makeatother

\begin{document}
\preprint{AIP/123-QED}

\title{Experimentally Calibrated Agentic TCAD Simulation for Field-Plate Geometric Optimization in Vertical $\beta$-Ga$_2$O$_3$ Schottky Barrier Diodes}

\author{Ke Zeng}
\thanks{Author to whom correspondence should be addressed: kzeng1@charlotte.edu}
\author{Nafis Imtiaz Rahman}%
 \affiliation{
  Electrical and Computer Engineering Department, University of North Carolina at Charlotte, Charlotte, NC 28223, USA
  }%

\date{25 December 2026}

\begin{abstract}
Can autonomous AI agents replace expert-intensive workflows that rely on commercially licensed TCAD software to optimize semiconductor devices? 
To address this question, an AI agent was tasked with optimizing the geometry of a double-field-plate (FP) termination in vertical $\beta$-Ga$_2$O$_3$ Schottky barrier diodes. A custom two-dimensional finite element method (FEM) solver was verified against Silvaco ATLAS, and two breakdown models were calibrated using single-FP measurements.
Given the design space and objective specified by the researchers, the agent chose to couple differential evolution with the local FEM solver, selected three seeding strategies, and autonomously determined the optimal double-FP geometry without commercial TCAD software.
All 15 independently initialized searches converged on the same design, with successive dielectric thickness increments of 140 and 550~nm and lateral spacings of 7 and 8~$\mu$m.
The double-FP design showed an approximately 14\% increase in mean breakdown voltage over the best single-FP design during experimental validation. 
Such an autonomous workflow could extend to more complex TCAD design problems and reduce the number of costly experimental trials.
\end{abstract}

\maketitle

\section{Introduction}

Artificial intelligence (AI) for science,\cite{Wang2023,Merchant2023,Boiko2023} and specifically AI for semiconductors, is an emerging field focused on accelerating iterative design and experimental verification.\cite{Kanarik2023,Chen2021,Panda2026} In power semiconductor device development, unit cell design, simulation, and layout are critical steps before physical experiments.\cite{Saha2007} A highly optimized experimental design before fabrication can reduce the number of experimental iterations. In particular, the geometric design of unit cells relies heavily on engineering experience and iterative simulation to balance the trade-offs imposed by device physics.\cite{Tian2019} This process is conventionally performed using commercially licensed technology computer-aided design (TCAD) software.\cite{Joishi2018,Choi2018,Kumar2022,Zeng2020,Dai2021} Recently, the development of large language model (LLM)-based AI agents\cite{Fan2026,Mondal2026} has enabled the rapid local generation and customization of simulation codes that could replace commercial TCAD software in many applications. More importantly, the engineering judgment involved in optimizing device geometry could itself be delegated to an AI agent.

$\beta$-Ga$_2$O$_3$ is a promising ultra-wide bandgap (UWBG) semiconductor for next-generation power electronics. Its 4.8 eV bandgap contributes to a high theoretical power figure of merit, and the technology for growing bulk single crystals is well established.\cite{Green2022,Pearton2018,Mastro2017} 
Over the past decade, high-performance $\beta$-Ga$_2$O$_3$ Schottky barrier diodes,\cite{Qin2023,Rahman2026} heterojunction diodes,\cite{Gilankar2024} and lateral\cite{Liu2023} and vertical field-effect transistors\cite{Liu2024,Saha2025} have been demonstrated, and the $p$-NiO$_x$/$n$-$\beta$-Ga$_2$O$_3$ heterojunction diode reported by Zhang et al.\cite{Zhang2022} achieved a power figure of merit of 13.2~GW/cm$^2$, exceeding the theoretical one-dimensional unipolar limits of both SiC and GaN.
However, designing power devices in $\beta$-Ga$_2$O$_3$ remains challenging, due to the lack of effective $p$-type doping and lower thermal conductivity than that of Si, SiC, and GaN.\cite{Green2022,Pearton2018} AI agents could help engineers explore a wider range of device designs within these constraints.

\begin{figure}[!t]
\centering
\includegraphics[width=\columnwidth]{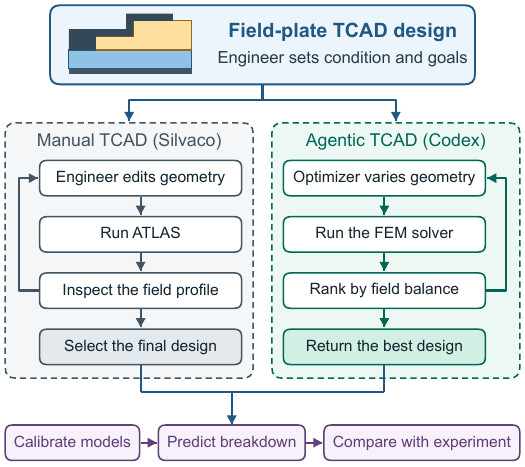}
\caption{\label{fig:workflow}Comparison of manual TCAD field-plate design vs. agentic optimization using the local FEM solver.}
\end{figure}

\begin{figure*}[!t]
\centering
\includegraphics[width=0.91\textwidth,trim=0 2bp 0 4bp,clip]{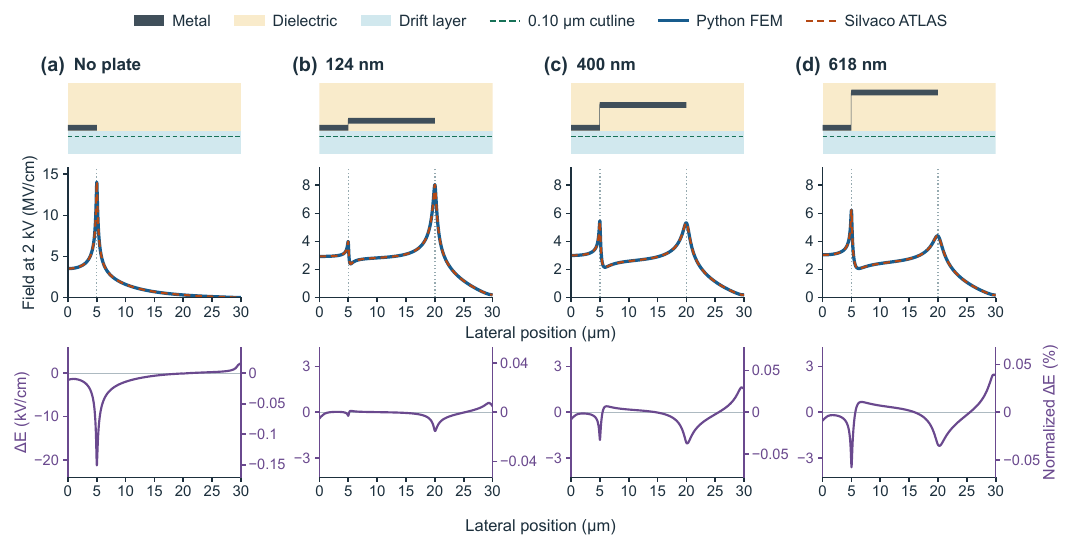}
\caption{\label{fig:fem-atlas}Numerical verification of the FEM solver against Silvaco ATLAS at 2~kV reverse bias. Device cross-sections and electric-field magnitudes are shown for (a) the unplated control and single field plates with dielectric thicknesses of (b) 124~nm, (c) 400~nm and (d) 618~nm. Field magnitudes are evaluated along the green dashed line 0.10~$\mu$m below the semiconductor surface. Each lower panel shows the difference $\Delta E = |\mathbf{E}_{\mathrm{FEM}}| - |\mathbf{E}_{\mathrm{ATLAS}}|$ in kV/cm and the same difference as a percentage of the maximum ATLAS field magnitude.}
\end{figure*}

This study focuses on the optimization of field-plate (FP) geometry in vertical $\beta$-Ga$_2$O$_3$ Schottky barrier diodes (SBDs) as an example to explore the potential of the agentic simulation workflow shown in Fig.~\ref{fig:workflow}. FPs are widely used in high-voltage power devices to reduce electric field crowding at the device edge, thereby suppressing reverse leakage and reducing the risk of premature breakdown. In this example, the design objective is to reduce the peak surface electric field at a given reverse bias, but the same workflow could be applied to other objectives, such as minimizing on-resistance or switching losses. In the conventional workflow, a device expert writes the input files for commercial TCAD software, runs the simulation, interprets the results, and selects the next geometry to test. In the agentic workflow, the engineer defines the design space and performance objective, and the AI agent develops custom simulation code and chooses a search strategy. The agent then uses the simulation results to decide which geometries to evaluate next, freeing the engineer from having to direct each iteration.

\section{Customized FEM Simulation Verification}

To determine how FP geometry affects electric field crowding at the edge of a reverse-biased SBD, a custom two-dimensional solver was developed using the finite element method (FEM) with the assistant of Codex GPT-5.6 Sol model. The fixed-charge model retained the positive charge of uniformly distributed, fully ionized donors ($N_\mathrm{D}=10^{16}~\mathrm{cm}^{-3}$) in the $\beta$-Ga$_2$O$_3$ drift layer and neglected mobile electrons and holes. For each FP geometry, Poisson's equation was solved on a mesh of linear triangular elements using the specified layer permittivities and electrode potentials. For verification, each structure was also simulated in Silvaco ATLAS using the same triangular mesh, fixed charge, and electrode potentials. The same numerical procedure was used to obtain the electric field from the negative gradient of the potential in both simulations.

\begin{figure*}[!t]
\centering
\includegraphics[width=\textwidth]{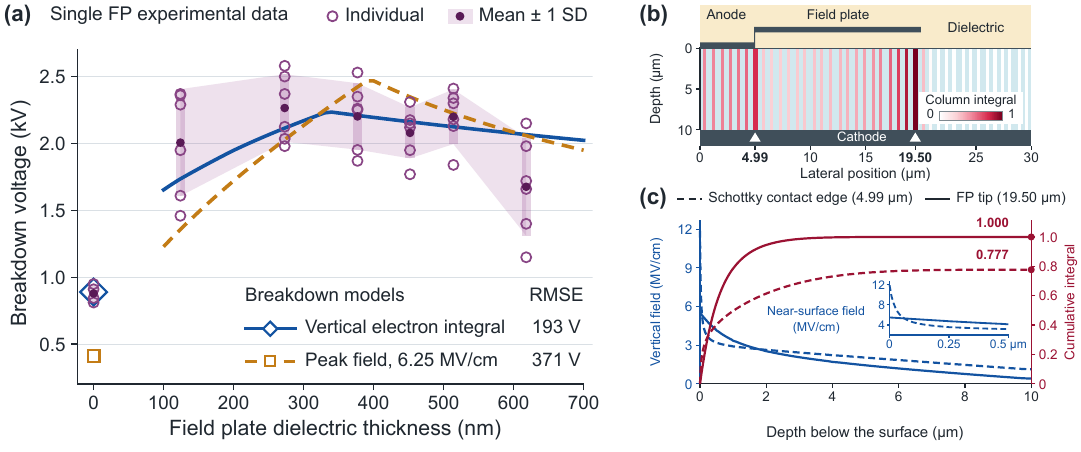}
\caption{\label{fig:single-fp-calibration}(a) Breakdown voltage versus FP dielectric thickness for single-FP SBDs. Purple open circles denote individual measurements and filled circles the means. The shaded band spans one sample standard deviation (SD) above and below the mean for each FP dielectric thickness. The root-mean-square error (RMSE) compares each model's predictions with the seven measured mean breakdown voltages. %
(b) Total electron integral along 40 of the 389 vertical paths in the 273~nm FP device at the predicted breakdown voltage of 2.115~kV. (c) Vertical field ($-E_z$) and cumulative electron integral along the paths marked by triangles in (b) near the Schottky contact edge (dashed) and FP tip (solid). The inset shows the field within 0.5~$\mu$m of the surface.}
\end{figure*}

Figure~\ref{fig:fem-atlas} compares electric field profiles for four representative FP configurations at 2~kV reverse bias along a cutline 0.10~$\mu$m below the semiconductor surface. An unplated SBD served as the control. The three single-FP SBDs had a 15~$\mu$m metal overhang beyond the Schottky edge and dielectric thicknesses of 124, 400, and 618~nm. The relative permittivity of the $\beta$-Ga$_2$O$_3$ drift layer was set to 10. For the FP dielectric, a relative permittivity of 3.97 was extracted from the measured accumulation capacitance of a metal--oxide--semiconductor test structure using the parallel-plate approximation~\cite{Rahman2026}. %
The cutline was chosen to avoid the interface singularity and sample the near-surface field used as a screening criterion for breakdown voltage analysis and FP geometry optimization. With increasing dielectric thickness, both solvers predicted a decrease in peak field at the FP tip and an increase at the Schottky edge. The two peaks were nearly equal at 400~nm. For each device, the maximum absolute difference between the FEM and ATLAS field magnitudes was below 0.2\% of the peak ATLAS field along the cutline. Thus, for identical geometry, material parameters, and fixed charge, the local FEM solver accurately reproduced the Silvaco ATLAS field profiles.

Furthermore, the two simulation engines differ fundamentally in their numerical formulation of Poisson's equation. The in-house electrostatic simulator employs the finite element method (FEM), whereas Silvaco ATLAS employs a box-integration-based finite volume method (FVM) with different mathematical formulations.\cite{Silvaco2006} Despite the different numerical discretization schemes, both implementations exhibited excellent agreement in the calculated two-dimensional electric-field distributions under equivalent electrostatic conditions.

\section{Calibration of FEM Simulator Breakdown Models}

Two models were considered for fitting and predicting the breakdown voltage of field-plated $\beta$-Ga$_2$O$_3$ SBDs. The first assumes that breakdown occurs when the peak electric field along the cutline in Fig.~\ref{fig:fem-atlas} reaches a specified limit, for example, 8~MV/cm. The second is based on the integral of the electron impact ionization coefficient along an assumed path from the anode toward the cathode. Since the two models can predict different breakdown voltages for the same FP geometry, both require calibration against measurements on devices that closely match the simulated structures. For this purpose, single-FP SBDs were fabricated in one batch on a single small diced piece of an HVPE-grown $\beta$-Ga$_2$O$_3$ wafer to minimize variations in processing and local doping. The dose series function of a Heidelberg maskless aligner was used to adjust the exposure dose locally so that the dielectric thickness beneath the FP was the only device parameter varied. This novel photo-dielectric FP fabrication process that enabled a 2.7-kV vertical $\beta$-Ga$_2$O$_3$ SBD (process detailed in a separate report\cite{Rahman2026}) made this same-wafer comparison possible, yielding precise measurements of breakdown voltage versus dielectric thickness for model calibration.

\begin{table}[!t]
\caption{\label{tab:ionization-parameters}Electron impact ionization parameters for $\alpha_n(F)=A\exp(-B/F)$ in $\beta$-Ga$_2$O$_3$. Identical parameter pairs share a row. The Cartesian directions refer only to the Monte Carlo calculations.}
\begin{ruledtabular}
\begin{tabular}{clrr}
Monte Carlo\cite{Ghosh2018} & Device study\footnote{The cited device studies report no common criterion for choosing among the Monte Carlo parameter sets.} & $A$ & $B$ \\
direction & & ($10^5$~cm$^{-1}$) & (MV/cm) \\
\hline
--- & This work & 2.29 & 14.56 \\
$x$ & Yao et al.\cite{Yao2023} & 7.90 & 29.2 \\
$y$ & Jang et al.\cite{Jang2022} & 21.6 & 17.7 \\
$z$ & Park and Hong\cite{Park2019} & 7.06 & 21.0 \\
--- & Sengupta et al.\cite{Sengupta2024} & 21.6 & 15.4 \\
\end{tabular}
\end{ruledtabular}
\end{table}

\begin{figure*}[!t]
\centering
\includegraphics[width=0.95\textwidth]{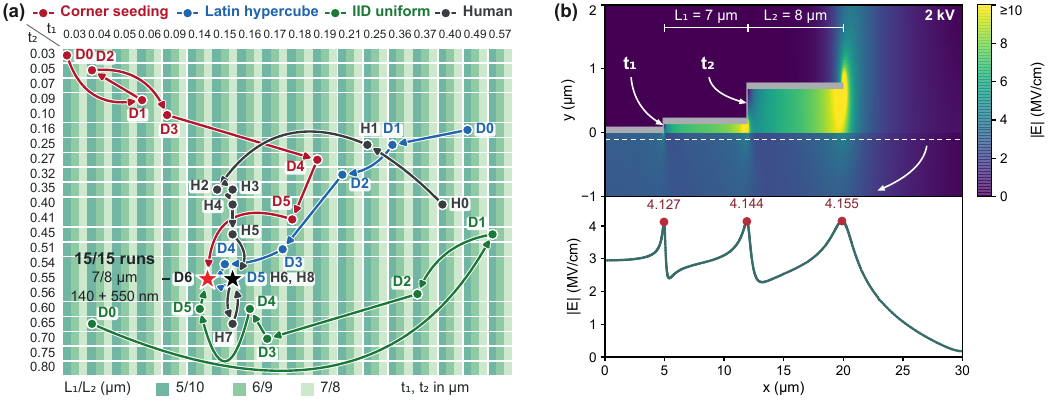}
\caption{\label{fig:double-fp-inverse-design}Inverse design of the double-FP geometry: (a) Representative agentic search paths (D0--D6) and reconstructed manual TCAD search path (H0--H8, dark gray). The red star marks the endpoint of all 15 agentic searches. The black star marks the manual design (H8, also blue D5). (b) Custom FEM simulation generated electric field map at 2~kV reverse bias for the finalized design and the corresponding cutline profile.}
\end{figure*}

Figure~\ref{fig:single-fp-calibration}(a) compares the measured breakdown voltages with those predicted by the two models. The dependence of breakdown voltage on FP dielectric thickness has a broad inverted U shape. The mean breakdown voltage rose from 0.88~kV for the unplated control to 2.01~kV at 124~nm, remained near 2.2~kV from 273 to 514~nm, and fell to 1.68~kV at 618~nm. The field cutline profiles in Fig.~\ref{fig:fem-atlas} help explain this trend. With a thin dielectric, the FP relieves field crowding at the Schottky edge but introduces a sharp field peak at the FP tip. As the dielectric thickens, the electrostatic coupling between the FP and the semiconductor weakens, and the field at the Schottky edge rises again. For a fixed peak-field limit, the breakdown voltage is therefore highest at an intermediate thickness, where the two peaks are nearly equal. After an initial comparison at 5, 6, and 7~MV/cm, the peak-field limit was fitted by least squares to the seven measured mean breakdown voltages. The best fit gave 6.25~MV/cm with equal weight assigned to each mean, including that of the unplated control.

The peak-field model captured the decline in breakdown voltage above 400~nm but underestimated the measured values below 300~nm. At 124~nm, for example, it predicted 1.36~kV, about 0.65~kV below the measured mean. One possible explanation is that the high field at the FP tip extends over too short a distance for appreciable impact ionization. To account for the spatial extent of this high-field region, the electron impact ionization coefficient was integrated along 389 vertical paths in the drift layer. For a path at lateral position $x$ and reverse bias $V$, the integral is \begin{equation}\label{eq:electron-integral} I(x,V)=\int_0^{z_s(x,V)} A\exp\!\left[-\frac{B}{F(x,z,V)}\right]\,dz.\end{equation} Here, $z$ increases from the semiconductor surface toward the cathode, and $F=-E_z$ is the field component driving electrons in the positive $z$ direction. The upper limit $z_s$ is the first depth at which $F$ becomes nonpositive or the cathode depth ($10~\mu\mathrm{m}$), whichever comes first. The predicted breakdown voltage is the lowest reverse bias at which $I$ reaches unity on any path. At the predicted breakdown voltage of the 273~nm device, $I$ reaches unity near the FP tip but only 0.777 near the Schottky contact edge [Fig.~\ref{fig:single-fp-calibration}(b)]. Although the vertical field at the surface is higher near the contact edge, the high field near the FP tip extends deeper into the drift layer [Fig.~\ref{fig:single-fp-calibration}(c)].

The vertical integration model was selected to reproduce the measured inverted U shape while providing best fit possible at the low end of the FP dielectric thickness range, particularly for the unplated control shown at 0~nm.
A joint least-squares fit to all seven mean breakdown voltages using the same FEM field maps yielded an ionization prefactor $A=2.29\times10^{5}~\mathrm{cm}^{-1}$ and a characteristic field $B=14.56~\mathrm{MV/cm}$, both plausible as effective parameters given their order-of-magnitude agreement with the literature values in Table~\ref{tab:ionization-parameters}. 
The integral model predicted 0.89~kV for the unplated control and 1.74~kV at 124~nm, reducing the overall root-mean-square error from 371 to 193~V. At 618~nm, however, it still overestimated the measured mean by 0.39~kV.

Given experimental evidence of hole self-trapping in $\beta$-Ga$_2$O$_3$, only electron impact ionization was considered.\cite{Kananen2017} The observed inverted U shape guided the choice of integration path. In a separate calculation, lateral integration along the near-surface cutline predicted that breakdown voltage continued to rise as dielectric thickness increased from 400 to 618~nm. Vertical integration reproduced the turnover but predicted a shallower decline than measured. The predominantly vertical field between the anode and cathode also supports this choice. Because field lines bend near the FP tip, the fitted $A$ and $B$ are best interpreted as effective parameters for this path.

Overall, the vertical electron integral is more accurate in modeling the breakdown voltages, but the peak field model is also useful for qualitative and fast approximation studies.

\begin{figure*}[!t]
\centering
\includegraphics[width=\textwidth]{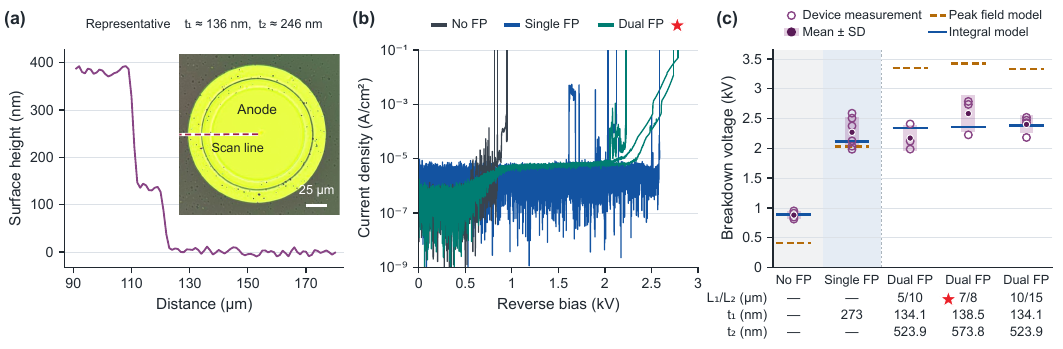}
\caption{\label{fig:double-fp-experiment}(a) Representative Alpha-Step surface profile of a fabricated vertical $\beta$-Ga$_2$O$_3$ double-FP SBD. The inset shows the scan line on the optical image. The step height in this example is smaller than that of the optimized design. (b) Reverse current-voltage (IV) characteristics for the unplated, single-FP (273~nm), and double-FP ($7/8~\mu\mathrm{m}$) groups in (c). (c) Measured and predicted breakdown voltages: The red star marks the optimized $7/8~\mu\mathrm{m}$ spacing dual FP design. The $5/10$ and $10/15~\mu\mathrm{m}$ groups are also presented for comparison. 
}
\end{figure*}

\section{Inverse design of double FP geometry}

The double-FP design is a natural extension of the single-FP design. Under reverse bias, a single FP extends the depletion region laterally beyond the Schottky contact edge, relieving field crowding there but introducing a second field peak at the FP tip. In the double-FP design, a step in the dielectric thickness introduces a third peak between the two, as shown in Fig.~\ref{fig:double-fp-inverse-design}(b). Balancing the three peaks can make the field along the semiconductor surface more uniform and lower the maximum field at a given reverse bias. The dielectric thickness is $t_1$ under the first FP and increases by $t_2$ at the step to a total of $t_1+t_2$ under the second FP. The step lies a distance $L_1$ from the Schottky contact edge, and the second FP extends a further $L_2$ from the step to its tip.

\subsection{Double field-plate geometric optimization}

Double-FP geometry optimization, a seemingly simple problem, can be surprisingly counterintuitive because the four design dimensions have no simple linear relationship to breakdown voltage. Fabrication constraints introduce sharp $90^\circ$ corners where electric field singularities complicate analytical approximations. Each candidate geometry therefore requires a mesh and a numerical field solution. The challenge is to find the optimum with as few simulations as possible.

In the forward calculations described above, the FEM solver provided the electric field profile for a given FP geometry. The inverse design problem was to determine which combination of dielectric thickness increments ($t_1$ and $t_2$) and lateral spacings ($L_1$ and $L_2$) would improve the breakdown voltage. The agentic workflow illustrated in Fig.~\ref{fig:workflow} was used for this search.
The researchers defined the design space and specified the objective of reducing the peak field while improving field uniformity. The three pairs of lateral spacings $(L_1,L_2)$ were $(5,10)$, $(6,9)$, and $(7,8)~\mu\mathrm{m}$, were specified. For each pair, $t_1$ ranged from 30 to 600~nm and $t_2$ from 30 to 800~nm, both in 10~nm increments. The peak-field model is used for rapid screening at a fixed reverse bias of 2~kV. 

The most intellectually demanding part of inverse design is deciding which geometry to simulate next. To automate this decision, the AI agent (Codex) chose differential evolution,\cite{Storn1997} coupled it to the verified local FEM solver, and selected three strategies for seeding the search. Candidate geometries were ranked using a score that favored a low peak field and a low spatial variation of the field magnitude along the cutline 0.10~$\mu\mathrm{m}$ below the semiconductor surface. For each pair of lateral spacings, the algorithm used these scores to guide the selection of dielectric thicknesses for the next iteration.

Figure~\ref{fig:double-fp-inverse-design}(a) shows representative search paths for corner seeding, Latin hypercube sampling, and independent and identically distributed (IID) uniform sampling. All 15 independent searches converged on the same optimum. On average, the agent screened 97.2\% fewer geometries than an exhaustive scan of the design grid. Despite the nearly equal lateral spacings ($L_1=7~\mu\mathrm{m}$ and $L_2=8~\mu\mathrm{m}$), the optimal $t_2$ was 550~nm, more than three times $t_1$ (140~nm), a counterintuitive result that would have been difficult to predict without simulation. 
In the finalized design, the three peaks differed by less than 1\% at 2~kV, as shown in Fig.~\ref{fig:double-fp-inverse-design}(b). The field map and cutline profile were generated entirely with the local FEM solver, without commercial TCAD software.
By choosing how to explore the design space and refine promising geometries, the agent took on a task that ordinarily requires engineering judgment. The optimizer selected successive candidates without human intervention. 

For comparison, an engineer drew on experience and physical intuition to guide an independent manual search in Silvaco ATLAS [Fig.~\ref{fig:double-fp-inverse-design}(a)]. In the initial design ($t_1=t_2=400$~nm), the field peaked at the Schottky edge. The engineer reduced $t_1$ to strengthen electrostatic coupling between the step and the semiconductor surface, then increased $t_2$ to relieve field crowding at the outer FP tip, ultimately arriving at nearly the same optimum as the agent through a labor-intensive and intellectually demanding process. Both designs had the same lateral spacings and $t_2$. Only $t_1$ differed, by 10~nm (140~nm for the agent and 150~nm for the engineer). This close agreement suggests that the agent can reproduce design decisions ordinarily made by experienced device engineers. The agent's design was evaluated via physical experiments described in the next subsection.

\subsection{Experimental Validation}

\begin{figure*}[!t]\centering
\includegraphics[width=\textwidth]{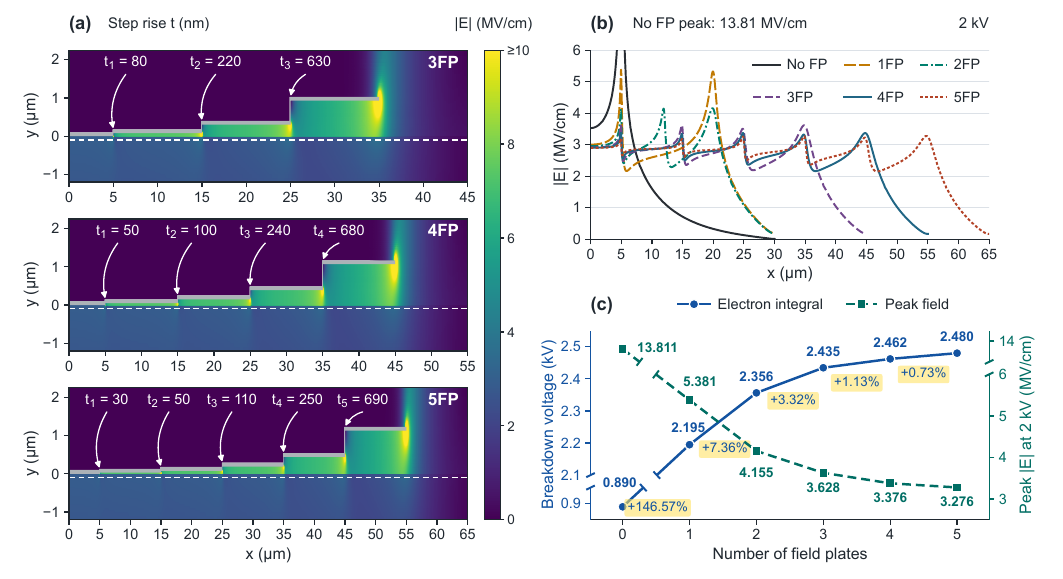}
\caption{\label{fig:multi-fp-saturation}Diminishing gains with additional field plates. (a) Simulated electric-field magnitude at 2~kV for the optimized three-, four- and five-plate designs. Each plate extends 10~$\mu\mathrm{m}$ laterally. $t$ denotes the rise at each step. (b) Electric-field profiles at 2~kV for zero to five field plates along the 0.10~$\mu\mathrm{m}$ below surface cutline. (c) Breakdown voltage predicted by the calibrated vertical electron integral model and peak field along the cutline at 2~kV. The unplated control ($N=0$) was included in the calibration. Blue percentages give the increase in predicted breakdown voltage relative to the preceding design.}
\end{figure*}

After the agent selected the geometry, the predicted improvement was tested against measurements on vertical $\beta$-Ga$_2$O$_3$ SBDs fabricated using the same photo-dielectric-defined FP process.\cite{Rahman2026} The optical image and Alpha-Step profile in Fig.~\ref{fig:double-fp-experiment}(a) illustrate how $t_1$ and $t_2$ were measured from the differences in mean height between adjacent plateaus. For this representative device, $t_1\approx136$~nm and $t_2\approx246$~nm. For the $7/8~\mu\mathrm{m}$ group marked with a red star in Fig.~\ref{fig:double-fp-experiment}(b) and (c), the measured increments were $t_1=138.5$~nm and $t_2=573.8$~nm, close to the 140 and 550~nm selected by the agent. The total dielectric thickness under the outer FP was 712.3~nm.

It is evident that SBDs with the double-FP spacings selected by the agent achieved higher breakdown voltages than those with the best single-FP design. The representative reverse characteristics in Fig.~\ref{fig:double-fp-experiment}(b) show that both single- and double-FP SBDs sustained substantially higher reverse voltages than the unplated SBD. The highest breakdown voltage measured for the double-FP SBDs was 2.787~kV. This represents an 8.0\% increase over the single-FP maximum of 2.580~kV. The mean breakdown voltage increased by 14.1\%, from 2.265~kV for the single-FP design to 2.583~kV for the $7/8~\mu\mathrm{m}$ double-FP design [Fig.~\ref{fig:double-fp-experiment}(c)].

The $5/10$ and $10/15~\mu\mathrm{m}$ layouts in Fig.~\ref{fig:double-fp-experiment}(c) served as comparison groups to examine how strongly breakdown depended on lateral spacing.
In the inverse design sweep, the peak field varied much more with dielectric thickness than with lateral spacing. Similarly, Fig.~\ref{fig:double-fp-experiment}(c) shows that the measured and modeled breakdown voltages varied only modestly across the three combinations of $L_1$ and $L_2$. Although the measured ranges overlapped, the selected $7/8~\mu\mathrm{m}$ layout had the highest mean breakdown voltage. 

Both calibrated breakdown models were evaluated at the reported dielectric thicknesses for each group in Fig.~\ref{fig:double-fp-experiment}(c) without refitting the parameters obtained from the single-FP calibration. The peak-field model correctly identified the $7/8~\mu\mathrm{m}$ geometry as the best of the three but overestimated the mean breakdown voltage for all three geometries. The vertical electron integral model gave a closer estimate for each geometry. For the $7/8~\mu\mathrm{m}$ group, it predicted 2.357~kV, compared with 3.419~kV from the peak-field model.

Despite this overestimate, the peak-field model provided a fast and effective way to screen candidate designs. Measurements confirmed that the double-FP design selected autonomously by the agent increased the mean breakdown voltage of $\beta$-Ga$_2$O$_3$ SBDs relative to the best single-FP design. More broadly, the experimentally validated agentic FEM workflow illustrates how engineers can define the design objective and constraints while delegating the choice of search strategy and final geometry to an AI agent.

\section{Multiple Field-plate saturation effect}

\begin{table}[!t]
\caption{\label{tab:fp-workload}FEM workload per search at 2~kV. Each design specifies all dielectric thicknesses and lateral lengths in the two-dimensional field-plate geometry. Times are cumulative across workers.}
\setlength{\tabcolsep}{2.2pt}
\begin{ruledtabular}
\begin{tabular}{lrrrr}
Field plates & 2 & 3 & 4 & 5 \\
Thickness step (nm) & 10 & 10 & 10 & 20 \\
\hline
\multicolumn{5}{c}{\textit{Exhaustive scan}\footnote{Only the two-FP grid was scanned in full. For three to five FPs, the estimates use the measured mean time per design during initial screening.}} \\
Designs & 13\,572 & 352\,871 & 25\,609\,510 & 46\,516\,522 \\
Mean time (sec/design) & 1.69 & 2.80 & 5.48 & 4.10 \\
Total time & 6.37~h & 11.5~d & 4.45~yr & 6.04~yr \\
\hline
\multicolumn{5}{c}{\textit{Differential evolution}} \\
Designs & 314 & 200 & 447 & 837 \\
Mean time (sec/design) & 1.06 & 3.86 & 5.48 & 4.10 \\
Total time & 5.6~min & 12.9~min & 40.9~min & 57.2~min \\
\end{tabular}
\end{ruledtabular}
\end{table}

The measured increase in breakdown voltage from one to two FPs naturally raises the question of when the benefit of adding more FPs begins to saturate. To address this question, the same FEM engine and calibrated breakdown models were used to extend the agentic inverse design study to three, four, and five FPs. In the double-FP study, the peak field was much more sensitive to dielectric thickness than to lateral spacing, and the measured breakdown voltage varied only modestly among the three lateral layouts. To limit the design space, the lateral length of each FP was therefore fixed at $10~\mu\mathrm{m}$, and only the dielectric thickness increments were varied [Fig.~\ref{fig:multi-fp-saturation}(a)].

Each additional FP introduces two geometric variables, a lateral length and a dielectric thickness increment. The manual TCAD search that proved effective for two FPs becomes prohibitively labor-intensive for three to five FPs, even with the lateral lengths fixed. Because the FPs are electrostatically coupled, an engineer would have to inspect the field profile after each simulation and decide which thicknesses to adjust next and by how much. The agent made these decisions autonomously using differential evolution. In the representative three-FP search, it evaluated 200 designs in 12.9~min of cumulative FEM time (Table~\ref{tab:fp-workload}). For five FPs, differential evolution reduced the cumulative FEM time from an estimated six years for an exhaustive scan of 46.5 million designs to 57.2~min. Reproducing even this reduced search manually in TCAD would require an engineer to evaluate 837 designs.

Figure~\ref{fig:multi-fp-saturation}(c) shows that the predicted gain in breakdown voltage diminishes with each additional FP. The first FP increased the predicted breakdown voltage by 146.6\% relative to the unplated SBD, and the second provided a further 7.4\% increase. The incremental gains fell to 3.3\%, 1.1\%, and 0.7\% for the third, fourth, and fifth FPs, respectively. Therefore, the double-FP design captured about 92\% of the total predicted gain from zero to five FPs, making it a practical compromise between breakdown voltage and fabrication complexity.

\section{Conclusion}

In this study, we have experimentally demonstrated that an LLM agent autonomously optimized a double-FP termination geometry in vertical $\beta$-Ga$_2$O$_3$ SBDs using a model calibrated with single-FP data. The central aspect is the delegation of critical engineering judgment itself. The measurements confirmed the predicted improvement, showing an approximately 14\% increase in mean breakdown voltage over the best single-FP design. In simulation, the agent jointly optimized the dielectric thicknesses for three, four, and five field plates, a task that becomes increasingly difficult as more coupled variables must be adjusted by hand. With validated models and well-defined performance targets, this agentic workflow could extend to the autonomous co-design of power device unit cells and circuits, balancing breakdown voltage, static and dynamic on-resistance, switching losses, and peak junction temperature.

\begin{acknowledgments}
The experimental work was done entirely in the UNC Charlotte Optics Nanofabrication Facility (ONF).
\end{acknowledgments}

\section*{Data Availability}

The data that support the findings of this study are available from the corresponding author upon reasonable request.

\bibliography{AED_AI_FPSBD_v3}%

\end{document}